\documentclass{aa}

\usepackage{newtxtext,newtxmath}
\usepackage[T1]{fontenc}
\usepackage{ae,aecompl}

\usepackage{natbib}
\bibpunct{(}{)}{;}{a}{}{,}

\usepackage{graphicx}
\usepackage{amsmath} 
\usepackage{amssymb} 
\usepackage{xcolor}
\usepackage[normalem]{ulem}
\usepackage{subcaption}
\usepackage{booktabs}
\usepackage[colorlinks, citecolor=blue, linkcolor=blue]{hyperref}
\usepackage{orcidlink}

\providecommand{\gaia}{\textsl{Gaia }}
\providecommand{\gaianospace}{\textit{Gaia}}
\providecommand{\kms}{km$~$s$^{-1}$ }
\providecommand{\kmsnospace}{km$~$s$^{-1}$}
\providecommand{\degr}{$^{\circ}~$}
\providecommand{\degrnospace}{$^{\circ}$}

\providecommand{\masyr}{mas$~$yr$^{-1}$ }

\newcommand{\kmskpc}{km$~$s$^{-1}~$kpc$^{-1}$ }

\nolinenumbers

\begin{document}

\title{Decomposing the LMC:\\disc, bar, and evidence for a stellar halo}
\titlerunning{Decomposing the LMC}

\author{Ó. Jiménez-Arranz\inst{1}\thanks{Co-first author.}
   \and D. Horta\inst{2}$^{\star}$
}

\authorrunning{Ó. Jiménez-Arranz and D. Horta}

\institute{{Lund Observatory, Division of Astrophysics, Department of Physics, Lund University, Box 43, SE-22100, Lund, Sweden\\  \email{oscar.jimenez\_arranz@fysik.lu.se}}
\and
{Institute for Astronomy, University of Edinburgh, Royal Observatory Edinburgh, Blackford Hill, Edinburgh EH93HJ, UK\\  \email{dhorta@roe.ac.uk}}
}

\date{Received <date> / Accepted <date>}

\abstract
{The LMC contains several stellar components whose properties are difficult to disentangle using spatial selections alone. The extensive line-of-sight velocity sample from \gaia Data Release 4 now makes it possible to separate these components kinematically.}
{We aim to kinematically decompose the LMC using 3D in-plane velocities, and in turn identify statistically its stellar disc and bar; we also aim to ascertain the potential existence of a stellar halo component.}
{We apply an extreme-deconvolution Gaussian mixture model (XDGMM) to the in-plane velocities of 205~908 LMC stars, accounting for measurement uncertainties. We use the resulting component probabilities to examine the stars’ spatial and kinematic distributions, compare their chemical properties using \textsl{APOGEE} data; we also model the spatial density of the newly identified stellar halo candidates.}
{The decomposition identifies three components with distinct spatial and kinematic distributions; we attribute to these to the disc, bar, and stellar halo. The disc rotates faster than the bar and the full sample, reaching approximately $80\,\mathrm{km\,s^{-1}}$, while the bar exhibits a quadrupolar pattern in radial velocity. Using the DSS method, we measure a bar pattern speed of $\Omega_{\rm p}=5.8\pm0.7\,\mathrm{km\,s^{-1}\,kpc^{-1}}$ for the bar sample; the measurement from the full sample is lower, $\Omega_{\rm p}=1.1\pm1.0\,\mathrm{km\,s^{-1}\,kpc^{-1}}$, showing its sensitivity to sample selection. The halo candidates have a broad velocity distribution and a centrally concentrated spatial distribution. Their density is well described by an elliptical power law with slope $\alpha=2.32^{+0.09}_{-0.08}$, axis ratio $q_{h}=0.94^{+0.04}_{-0.04}$, and scale radius $R_0=0.52^{+0.07}_{-0.07}\,\mathrm{kpc}$. We estimate that $19\%$ of the stars assigned to this component are unbound.}
{Our kinematic decomposition provides substantial evidence for a stellar halo component in the LMC, alongside high-confidence members belonging to its disc and bar. The component membership probabilities offer a resource for future studies of the structure and evolution of the LMC.}


\maketitle
\nolinenumbers

\section{Introduction}
\label{sec:introduction}

The LMC and SMC (hereafter, the XMC system) are the closest and most massive satellite galaxies of the Milky Way (MW). At approximately $\sim50$--$60$ kpc in distance \citep{pietrzynski19, Cioni2000}, these twin galaxies offer the unique opportunity to study resolved galaxy formation physics in systems beyond the MW with exquisite detail; their proximity enables precise measurements of the properties, motions, and chemical compositions of their stellar populations. Thus, the XMC provide an astrophysical laboratory to understand star formation and chemical enrichment or galaxy dynamics in galaxies in the lower-mass regime.  

With the advent of \textsl{Gaia} \citep{gaiadr2mission,gaiadr3summary,gaiadr4-content} and large-scale stellar surveys (e.g., \textsl{MCPS}: \citealp{Zaritsky2004};  \textsl{MAPS}: \citealp{Majewski2009}; \textsl{OGLE}: \citealp{Wyrzykowski2011}; \textsl{STEP}: \citealp{Ripepi2014}; \textsl{SMASH}: \citealp{Nidever2017}; \textsl{VISCACHA}: \citealp{maia19}; \textsl{MagES}: \citealp{Cullinane2020}; \textsl{DELVE}: \citealp{Drlica2021}; \textsl{Magellanic Genesis}: \citealp{Nidever2026}), we have now collected precise photometric, astrometric, and spectroscopic measurements for vast samples of XMC stars. Building on previous works \citep[e.g.,][]{Elmegreen1980, Gallagher1984, Bothun1988, vandermarel01,vdm02,Olsen2002, nikolaev04,kallivayalil06lmc,Kallivayalil2013,vandermarel&kallivayalil2014,Yozin2014}, these data have enabled a detailed characterisation of the XMC's internal kinematics \citep[e.g.,][]{Zivick2019,wan20, luri20, Cullinane2022a, Cullinane2022b, jimenez-arranz23a, dhanush2024,jimenez-arranz24a, jimenez-arranz25a, araya25, Oden2026, scholch26, GCjimenez-arranz26c}, their star formation histories \citep[e.g.,][]{Rubele2018,Ruiz2020, Mazzi2021,massana22}, and their element abundance patterns \citep[e.g.,][]{Swaelmen2013, nidever20, Hasselquist2021, povick23c, povick24}. Initial results using this exquisite data have constrained the properties of the LMC's main components, such as the bar and spiral arm(s) \citep{cioni2000_denis,Haschke&Grebel&Duffau2012, luri20,grady21,jimenez-arranz24a,araya25,GCjimenez-arranz26c}, and these data (and results from earlier studies) also hint at the existence of a stellar halo component \citep{Minniti_2003, Borissova2004, Majewski2009, Pejcha2009}, although see \citet{Subramaniam2006,Subramaniam_2009} for a counter argument. 

While the collection of all these revolutionising data has provided an exquisite global picture of the kinematics of the LMC, measuring the properties of its different galactic components has insofar been restricted to samples primarily selected using on-sky positions, without any kinematic information. However, kinematically differentiating the LMC's different components would help obtain cleaner samples, yielding more robust inferences of the properties of the bar, disc, and proposed stellar halo. Due to the lack of line-of-sight velocity measurements for vast samples of XMC stars, this has insofar not been possible. However, with the advent of \textsl{Gaia} DR4 \citep{gaiadr4-content}, and the colossal line-of-sight velocity measurements it has delivered for LMC stars \citep{GCjimenez-arranz26c}, it is now possible to fully decompose the LMC kinematically.

In this work, we use 5D phase-space measurements of $205~908$ LMC stars to decompose its various Galactic components kinematically, using the 3D velocity vector $\vec{\boldsymbol{v}} = [v_R, v_\phi, v_{z'}]$. In Sect.~\ref{sec:data}, we summarise the data used. In Sect.~\ref{sec:method}, we identify the LMC’s bar, disc, and stellar halo, compare their kinematics, and examine their chemical properties using \textsl{APOGEE} data. In Sect.~\ref{sec:measurements}, we measure the properties of the LMC bar and halo components. We then discuss the implications of our findings and list our conclusions in Sects.~\ref{sec:discussion} and \ref{sec:conclusions}, respectively.

\section{Data}
\label{sec:data}

We use the clean \gaia DR4 LMC sample presented by \citet{GCjimenez-arranz26c}, which contains $14~013~185$ stars. Of these, $209~766$ have measured line-of-sight velocities $v_{\mathrm{LOS}}$ (see their Table~2); we restrict our sample to this subset for our kinematic decomposition. For this sample, we use the sky positions, proper motions, line-of-sight velocities, $G$-band magnitudes and colours (ie., $G_{\text{BP}}-G_\text{RP}$) delivered by \gaia DR4; the typical $v_{\mathrm{LOS}}$ and proper motion uncertainty from \gaia DR4 is $0.015$ \masyr and $5.8$ \kms ($0.025$ \masyr at the LMC distance), respectively. The parent LMC sample in \gaia DR4 is complete for $G<17.65$ \citep[see Fig~9 in][]{Frankel2025}.  

The residual MW contamination in the LMC clean sample with line-of-sight velocity information is estimated to be approximately $2\%$ (see Sect.~2.3.1 in \citealt{GCjimenez-arranz26c}). To obtain a purer sample and better distinguish the LMC’s kinematic structures, we further exclude stars with $v_{\text{LOS}} < 125$ \kmsnospace, which are likely to be MW contaminants. This selection removes $3~858$ stars and leaves a sample of $205~908$ LMC stars with line-of-sight velocity information for our analysis (see the top panel of Fig.~B.6 in \citealt{GCjimenez-arranz26c} for the line-of-sight distribution of this sample). We refer the reader to \citet{GCjimenez-arranz26c} for a detailed description of the LMC sample selection in \gaia DR4. 

Furthermore, we complement the \gaia DR4 data by crossmatching this catalogue with observations from the seventeenth data release of the Apache Point Observatory Galactic Evolution Experiment (\textsl{APOGEE} DR17) spectroscopic survey \citep{majewski17, Abdurrouf22}.  For this sample, we only use the \textsl{APOGEE} DR17 determined stellar parameters and surface element abundance ratios. To select \textsl{APOGEE} DR17 LMC stars, we follow the procedure from \citet[][]{Hasselquist2021}, changing the adopted cuts slightly (see detailes about the \textsl{APOGEE} survey in that work). We first select stars within a $15^{\circ}$ projected distance from the LMC centre ($\alpha_{\mathrm{LMC}} = 80.894^{\circ}; \delta_{\mathrm{LMC}}=-69.756^{\circ}$). For this $d_{\mathrm{proj}}<15^\circ$ sample, we fit a two component Gaussian mixture model (GMM) to the resulting $v_{\mathrm{LOS}}$ distribution to identify the $v_{\mathrm{LOS}}$ peak belonging to the LMC, and select stars within $3~\sigma$ of the LMC peak (namely, $157<v_{\mathrm{LOS}}<378$ \kmsnospace). Following, we fit a 2D Gaussian mixture model to this sample in proper motion space, and select LMC candidate stars as those with a probability $0.9$ of belonging to the Gaussian centred on the LMC ($\mu_{\alpha*} = 1.843, \mu_\delta = 0.307$ mas year$^{-1}$). Finally, we remove bright red supergiants, Asymptotic Giant Branch (AGB) stars, carbon stars, and hot young stars by drawing a polygon in the \gaia colour-magnitude diagram (CMD) to select red giant branch stars below the tip of the red giant branch ($G\gtrsim15.3$). These selections yield a sample of $6~042$ LMC \textsl{APOGEE} DR17 stars; we select the final working sample by applying a signal-to-noise ratio cut above $20$, yielding $5~951$ LMC stars. Finally, we crossmatch this sample with our \gaia DR4 line-of-sight velocity sample and obtain a final \gaianospace-\textsl{APOGEE} sample comprised of $3~993$ stars.

\begin{figure}
    \centering
    \includegraphics[width=0.9\columnwidth]{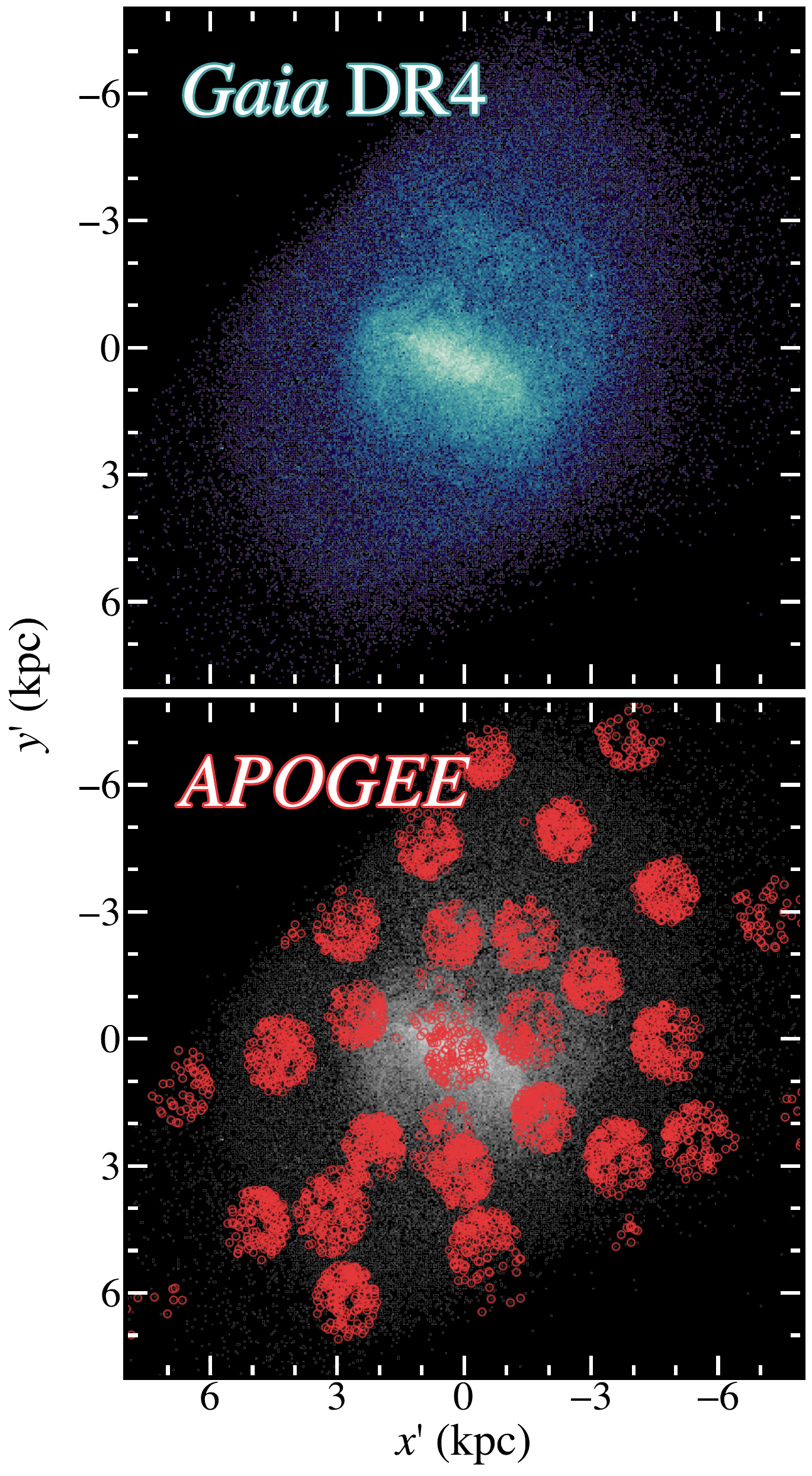}
    \caption{Comparison of the stellar density distributions of the LMC \gaia DR4 sample with line-of-sight velocity measurements ($205~908$ stars; top panel) and the \gaianospace-\textsl{APOGEE} sample ($3~993$ stars; bottom panel). The \gaia DR4 sample is shown as a 2D histogram in color in the top panel and in black and white in the bottom panel. Individual \gaianospace-\textsl{APOGEE} stars are overplotted as red circles in the bottom panel. All maps are shown in the LMC in-plane $(x', y')$ Cartesian coordinate system. To mimic how the LMC is seen in the sky, the plotted data has both axes inverted.}
    \label{fig:samples}
\end{figure}

The final \gaia DR4 LMC sample with line-of-sight velocities we use to perform the kinematic decomposition is shown in the top panel of Fig~\ref{fig:samples}. Similarly, the \textsl{APOGEE} DR17 LMC sources in this sample are shown (in red) in the bottom panel. 

\section{Kinematic decomposition of the LMC}
\label{sec:method}

First, in Sect.~\ref{subsec:xdgmm}, we describe the Gaussian mixture model used in this work and the samples used in the subsequent analyses. In Sect.~\ref{subsec:components}, we identify the three LMC components: the bar, disc, and stellar halo. We then compare their internal kinematics using two-dimensional maps and one-dimensional profiles in Sects.~\ref{subsec:kin_maps} and \ref{subsec:kin_profil}, respectively. Finally, in Sect.~\ref{subsec:chem_composit}, we characterise the chemical properties of the LMC components using the \textsl{APOGEE} data.

\subsection{Modelling the velocity distribution with XDGMM}
\label{subsec:xdgmm}

We fit an extreme-deconvolution Gaussian mixture model (XDGMM; \citealp{Bovy2011}) to the three-dimensional velocities of $205~908$ LMC stars with line-of-sight velocity measurements. We denote the velocity vector of star $i$ by $\vec{\boldsymbol{v}}_i=(v_{R,i},v_{\phi,i},v_{z',i})$. 

We obtain the LMC internal (de-projected) positions $(x',y')$ and velocities $(v_{x'},v_{y'},v_{z'})$ from \citet[][see their Appendix C for details]{GCjimenez-arranz26c}. These quantities were derived by applying the coordinate transformation of \citet{vandermarel01,vdm02} to express the \gaia observables in the LMC disc reference frame.\footnote{The data are available in the \texttt{gaiadr4.lmc\_smc\_members} table in the \gaia Archive.} The de-projection assumes that all stars lie in the $z'=0$ plane; for stars within $R'\lesssim6 \rm kpc$ like those modelled here, this is a reasonable assumption \citep{Oden2026}. Following \citet[][Sect.~4.2 and Table~4]{GCjimenez-arranz26c}, we adopt an inclination of $i = 28.5^{+5.7}_{-2.8}\,^\circ$, an orientation angle of $\Omega = 31.8^{+7}_{-7}\,^\circ$, and an LMC centre at $(\alpha_0,\delta_0) = (80.98^{+0.33}_{-0.07},-69.30^{+0.04}_{-0.14})\,^\circ$. We also adopt a systemic proper motion of $(\mu_{\alpha*,0},\mu_{\delta,0}) = (1.843^{+0.006}_{-0.002},0.347^{+0.015}_{-0.004})$ \masyr and a line-of-sight velocity of $v_{\mathrm{LOS},0}=266^{+1}_{-0}$ \kms taken from the same work. We then convert the in-plane Cartesian velocities $(v_{x'},v_{y'},v_{z'})$ into cylindrical components to obtain the velocity vector used in the GMM model.

For each star, we estimate the velocity measurement covariance matrix $\boldsymbol{Q}_i$ by Monte Carlo propagation through the coordinate transformation. We draw the sky coordinates and proper motions from a multivariate normal distribution using the reported \gaia uncertainties and astrometric correlations, and draw the line-of-sight velocity independently using its reported uncertainty. We transform $N_{\mathrm{MC}}=1000$ draws for each star into velocity space and estimate $\boldsymbol{Q}_i$ as the sample covariance of the resulting velocity vectors:
\begin{equation}
    \boldsymbol{Q}_i =
    \frac{1}{N_{\mathrm{MC}}-1}
    \sum_{s=1}^{N_{\mathrm{MC}}}
    \left(\vec{\boldsymbol{v}}_{i,s}
    -\overline{\vec{\boldsymbol{v}}}_i\right)
    \left(\vec{\boldsymbol{v}}_{i,s}
    -\overline{\vec{\boldsymbol{v}}}_i\right)^{\mathsf T},
\end{equation}
where $\overline{\vec{\boldsymbol{v}}}_i$ is the mean of the Monte Carlo velocity samples for star $i$. We approximate the propagated measurement-error distribution in velocity space as Gaussian with covariance $\boldsymbol{Q}_i$.

Under the extreme-deconvolution formalism, the measured velocity of star $i$ is a noisy observation of its true velocity:
\begin{equation}
    \vec{\boldsymbol{v}}_i =
    \boldsymbol{R}_i\vec{\boldsymbol{v}}_{i,\mathrm{true}}
    + \boldsymbol{\epsilon}_i,
    \qquad
    \boldsymbol{\epsilon}_i \sim
    \mathcal{N}(\boldsymbol{0},\boldsymbol{Q}_i).
\end{equation}
All three velocity dimensions are observed, so $\boldsymbol{R}_i=\boldsymbol{I}$. We model the probability density of the true velocities as a mixture of $K$ Gaussians:
\begin{equation}
    p(\vec{\boldsymbol{v}}_{\mathrm{true}})
    = \sum_{j=1}^{K}
    \alpha_j\,
    \mathcal{N}(\vec{\boldsymbol{v}}_{\mathrm{true}}
    \mid\boldsymbol{m}_j,\boldsymbol{V}_j),
    \qquad
    \sum_{j=1}^{K}\alpha_j=1,
\end{equation}
where $\alpha_j$, $\boldsymbol{m}_j$, and $\boldsymbol{V}_j$ are the weight, mean, and covariance matrix of component $j$, respectively. For an observed velocity vector $\vec{\boldsymbol{v}}_i$, the likelihood is
\begin{equation}
    p(\vec{\boldsymbol{v}}_i\mid\theta,\boldsymbol{Q}_i)
    = \sum_{j=1}^{K}
    \alpha_j\,
    \mathcal{N}\!\left(
    \vec{\boldsymbol{v}}_i
    \mid \boldsymbol{R}_i\boldsymbol{m}_j,
    \boldsymbol{T}_{ij}
    \right),
\end{equation}
where
\begin{equation}
    \boldsymbol{T}_{ij}
    = \boldsymbol{R}_i\boldsymbol{V}_j\boldsymbol{R}_i^{\mathsf T}
    + \boldsymbol{Q}_i,
    \qquad
    \theta=\{\alpha_j,\boldsymbol{m}_j,\boldsymbol{V}_j\}_{j=1}^{K}.
\end{equation}
Since $\boldsymbol{R}_i=\boldsymbol{I}$ in our case,
$\boldsymbol{T}_{ij}=\boldsymbol{V}_j+\boldsymbol{Q}_i$.

We obtain the reported mixture parameters and membership probabilities with the expectation--maximization implementation of XDGMM in \texttt{astroML} \citep{Holoien2017}. For each value of \(K\), we perform five fits using different random seeds and retain the one with the highest log-likelihood. Each fit uses a maximum of $1000$ iterations and a convergence tolerance of $N \times 10^{-5}$, where $N=205~908$ is the number of stars in the sample.

As an independent cross-check, we also maximize the same XDGMM likelihood with a custom L-BFGS-B implementation. We initialize this fit with a full-covariance \texttt{GaussianMixture} model from \texttt{scikit-learn} \citep{sklearn} and use multiple perturbed initial conditions. After matching the component labels, the two implementations yield very similar component parameters and star-by-star membership probabilities. We therefore use the \texttt{astroML} XDGMM fit for the reported sample and parameters, and the custom optimizer as a cross-check.

We fitted XDGMMs with $K=2$, $3$, and $4$ components and compared them using the Bayesian Information Criterion \citep[BIC;][]{Schwarz1978}. The $K=3$ and $K=4$ models have the lowest BIC values ($\mathrm{BIC}=5.97\times10^6$ at the quoted precision), both improving on the $K=2$ model ($\mathrm{BIC}=6.00\times10^6$). We adopt the $K=3$ model for the remainder of this work because it provides a simpler description of the LMC velocity distribution while retaining a similarly good fit to the data.

\begin{figure*}
    \centering
    \includegraphics[width=\textwidth]{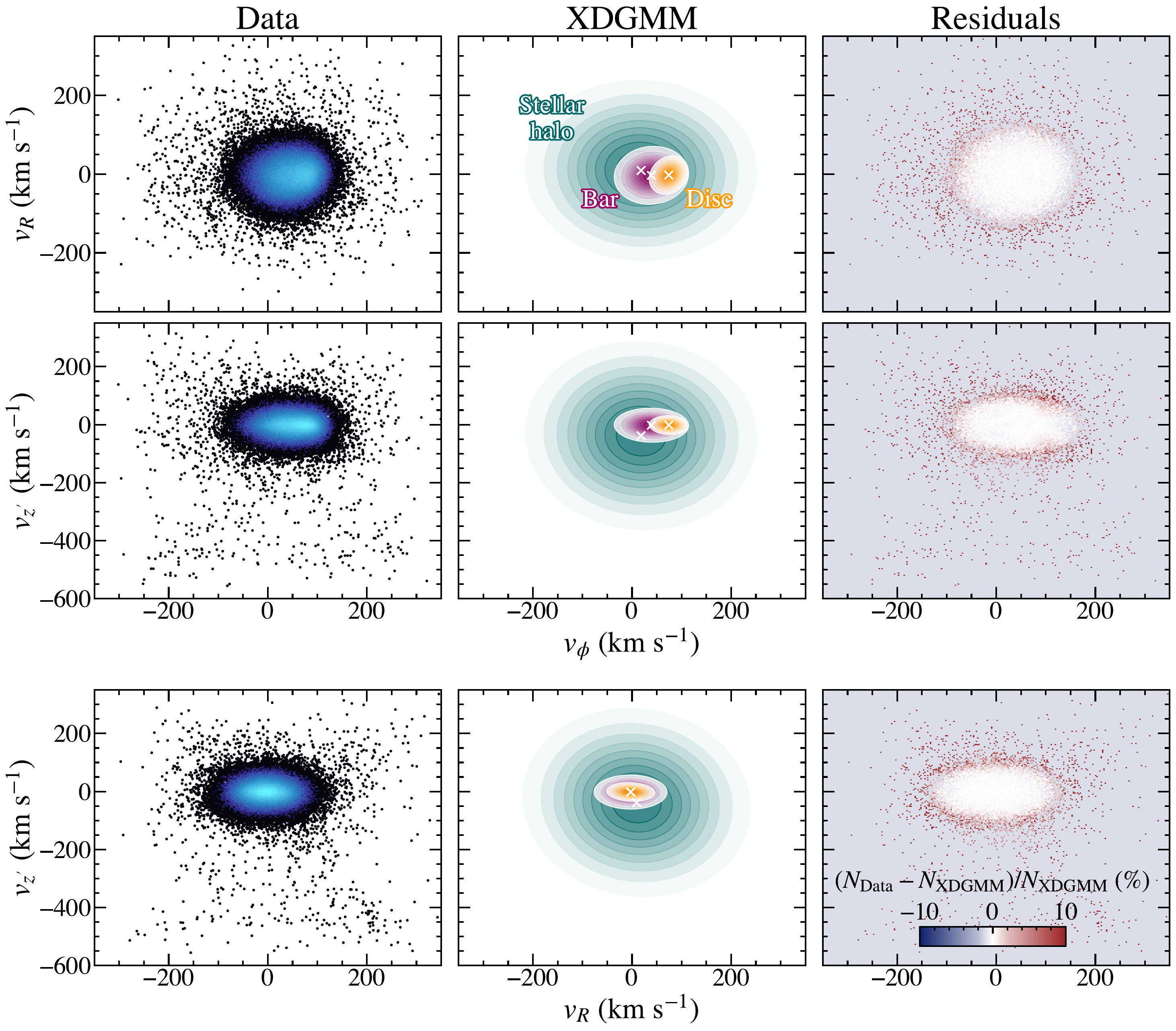}
    \caption{Left panel shows the two-dimensional density distribution in the velocity space of the LMC sample. Bins containing at least five stars are shown as a histogram; stars in less populated bins are plotted individually. The central panel shows the three XDGMM components of the best-fitting model ($K=3$), labeled ``Disc'' (golden orange), ``Bar'' (magenta), and ``Stellar halo'' (teal). The right panel shows the percentage residuals, calculated as $(\mathrm{data}-\mathrm{model})/\mathrm{model}\times100$.}
    \label{fig:GMM}
\end{figure*}

Figure~\ref{fig:GMM} shows the 2D density distribution in the velocity space of our LMC sample (left), the components of the best model fit with $K=3$ components (centre), and the percentage residuals (ie., [data$-$model]/model, right); in the centre panel, we have named the different components we identify as ``Disc'' (golden orange), ``Bar'' (magenta), or ``Stellar halo'' (teal) based on our interpretation of the distribution of the data in the positions and velocity space (see Sect~\ref{subsec:components}). Overall, the residuals from our model fits are small ($<8\%$), and are approximately~$0$ where the majority of the data sit in these velocity diagrams; this result illustrates that our kinematic Gaussian decomposition has successfully described the distribution of the data. Moreover, despite the strong overlap between the proposed disc, bar, and stellar halo components in the $v_{z'}$-$v_R$ planes, these components separate in the $v_R$-$v_\phi$ and $v_{z'}$-$v_\phi$ planes. Here, the disc shows the mean with the highest $v_\phi$ value ($v_{\phi,\mathrm{disc}} = 74$~\kmsnospace), then the bar ($v_{\phi,\mathrm{bar}} = 39$~\kmsnospace), and last the stellar halo ($v_{\phi,\mathrm{halo}} = 18$~\kmsnospace). The stellar halo exhibits an asymmetric distribution in $v_z'$, with a larger contribution from negative velocities. As shown in Fig.~11 of \citet{jimenez-arranz23a}, negative $v_z'$ corresponds to motion away from the observer. Thus, the asymmetry indicates a stronger contribution from stars moving away from us (i.e., away from the MW). 

In this work, we use two complementary approaches to account for component membership. To qualitatively characterise the individual structures, we construct hard-assignment (``absolute'') samples by assigning a star to a component only when its posterior membership probability exceeds 0.67. Because the component probabilities sum to unity, this threshold means that the most likely component is at least twice as probable as the second most likely component. Stars that do not meet this criterion are labelled ``Unclassified''. This conservative selection prioritises sample purity over completeness and leaves many stars unclassified. We use the ``absolute'' samples primarily for the more qualitative and visual parts of the analysis. With this hard assignment, the disc, bar, and stellar halo samples contain: $42~430$; $110~789$; and $1487$ stars, respectively, with $51~202$ stars being unclassified.

On the other hand, for estimates of global LMC properties, we instead use the full parent LMC sample and weight each star’s contribution to the disc, bar, and stellar halo by its posterior membership probabilities. This is important because it retains information from stars whose component membership is uncertain, rather than excluding them from the analysis. The fitted mixture weights, hard-assignment sample sizes, and the mean and standard deviation values for each component are reported in Table~\ref{tab:gaussian_fits}. Hereafter, the caption of each figure and table specifies which sample is used.

\begingroup
\setlength{\tabcolsep}{5pt}
\renewcommand{\arraystretch}{1.2}
\begin{table*}
\caption{Parameters of the three-component Gaussian mixture fitted in $(v_R, v_\phi, v_{z'})$.}
\centering
\begin{tabular}{lcccccccccccc}
\hline
\hline
Component &
$N$ &
Weight &
$\langle v_R\rangle$ &
$\langle v_\phi\rangle$ &
$\langle v_{z'}\rangle$ &
$\sigma_{v_R}$ &
$\sigma_{v_\phi}$ &
$\sigma_{v_{z'}}$ &
$\rho_{v_R,v_\phi}$ &
$\rho_{v_R,v_{z'}}$ &
$\rho_{v_\phi,v_{z'}}$ & 
$M_{\star}$
\\ \hline
Disc & 42~430 & 0.32 & -2 & 74 & -2 & 23 & 18 & 15 & 0.19 & -0.10 & -0.05 &$ 0.74\times10^{9}$\\
Bar & 110~789 & 0.67 & -3 & 39 & -2 & 34 & 35 & 27 & 0.06 & -0.01 & -0.03 &$ 1.47\times10^{9}$\\
Stellar halo & 1487 & 0.01 & 9 & 18 & -38 & 107 & 109 & 152 & -0.02 & -0.06 & -0.03 &$ 0.22\times10^{8}$\\
\hline
\end{tabular}
\tablefoot{From left to right, the table lists the number of stars, $N$, in each component of the hard-assignment (``absolute'') sample, defined by a membership probability greater than 0.67; the fitted mixture weight; the mean and standard deviation ($\sigma$) of each velocity component; and the correlation coefficients between each pair of velocity components. A total of $51~202$ stars are classified as ``Unclassified'' and are not included in the hard-assignment counts. Only $N$ refers to the hard-assignment sample; all other quantities are parameters of the XDGMM. We also notice that the XDGMM mixture weight need not exactly match the fraction of stars assigned to that component in the hard-assignment sample. Velocity moments are given in \kmsnospace. The last column indicates an approximate mass contribution to the total stellar mass budget of the LMC in $M_{\odot}$, computed by multiplying the XDGMM weight by the total stellar mass of the LMC \citep[$\approx2.2\times10^9\,M_{\odot}$;][]{vdm02}.}
\label{tab:gaussian_fits}
\end{table*}
\endgroup

\subsection{Identification of the LMC bar, disc, and stellar halo components}
\label{subsec:components}

One diagnostic that can be used to kinematically decompose the LMC's components is the Toomre diagram \citep{Toomre1964}, that compares the amount of kinetic energy of stars in the direction of rotation (namely, azimuthal velocity, $v_\phi$) to the amount in the direction perpendicular to rotation (i.e., $\sqrt{v_R^2 + v_{z'}^2}$). This kinematic plane has been used extensively to define stars in the disc component of galaxies; in the MW, selecting stars in the Galactic disc or halo using the Toomre diagram has been a common exercise \citep[e.g.][]{Bensby2003, Schonrich2009,Nissen2010,Bensby2014,Bonaca2017,Helmi2018,Katz2018, Nikakhtar2021,Fernandez_Alvar_2025}.

\begin{figure*}
    \centering
    \includegraphics[width=\textwidth]{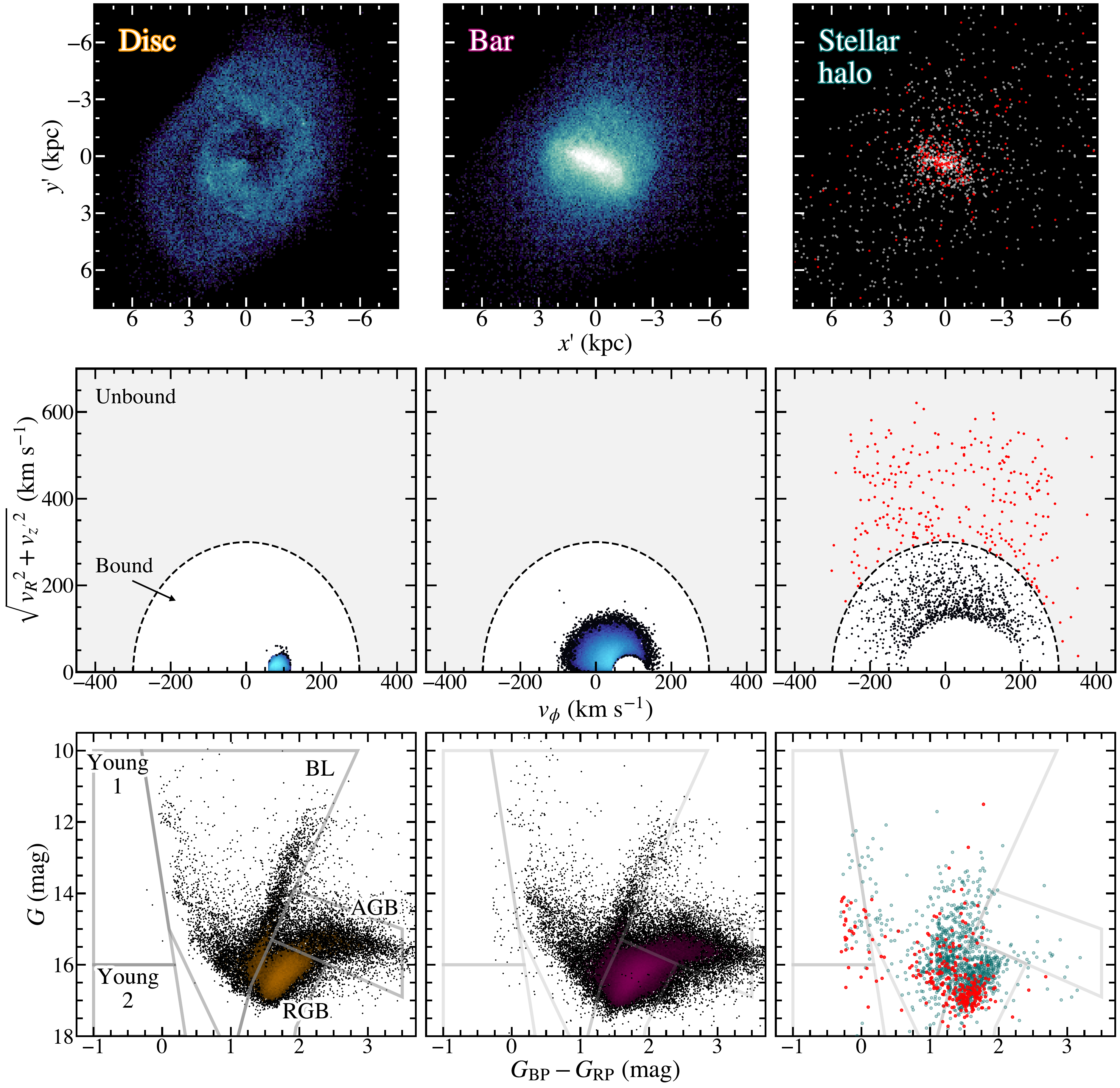}
    \caption{Characterization of the three LMC components identified with the XDGMM, shown from left to right: disc, bar, and stellar halo. This plot shows the hard-assignment samples. The top row shows their spatial distributions in the LMC in-plane $(x', y')$ Cartesian coordinate system. To mimic how the LMC is seen in the sky, the plotted data has both axes inverted. The disc and bar distributions are shown as two-dimensional histograms, while individual stars are plotted for the stellar halo. The middle row shows the Toomre diagrams, comparing the azimuthal velocity with the velocity component perpendicular to the direction of rotation. The white and grey backgrounds indicate the regions below and above the adopted escape speed, $v_{\rm esc}=300\,\mathrm{km\,s^{-1}}$, respectively; unbound stars are shown in red (the same colour coding is used in the top and bottom rows). The bottom row shows the CMDs. The polygons mark the regions associated with different evolutionary phases, following \citet{luri20}. BL, AGB, and RGB denote the blue loop, asymptotic giant branch, and red giant branch, respectively. For the middle and bottom rows we display bins containing five or more stars; otherwise, we show individual stars as a scatter plot.}
    \label{fig:density_toomre_cmd}
\end{figure*}

The top row of Fig.~\ref{fig:density_toomre_cmd} shows the in-plane stellar density distributions of the three LMC components identified with the XDGMM (see Sect.~\ref{subsec:xdgmm}), while the second row shows their Toomre diagrams. From left to right, the columns show the disc, bar, and stellar halo. Each column includes only stars with a membership probability greater than 0.67 for the corresponding component, forming the hard-assignment samples.

In each Toomre diagram, the dashed circle centred on $(0,0)\,\mathrm{km\,s^{-1}}$ marks the adopted escape velocity ($v_{\mathrm{esc}}=300\,\mathrm{km\,s^{-1}}$), calculated using the recent estimates place the LMC halo mass \citep[$M_{\text{LMC}}=1$--$3\times10^{11}\,M_\odot$:][]{vasiliev23,BeslaKallivayalil2026} and adopting the Hernquist models of \citet{laporte2018} that are calibrated to reproduce the LMC's observed inner mass. Given this escape velocity threshold, we classify stars inside and outside this boundary as bound and unbound, respectively. All stars assigned to the disc and bar components lie within the boundary (bound stars), whereas a non-negligible fraction of the stellar halo sample lies outside it ($282$ stars, or $19.0\%$). We discuss these unbound halo stars in more detail in Sect.~\ref{discussion:halo}.

The in-plane distributions show distinct spatial patterns. The disc component traces the LMC spiral arm (top left panel of Fig.~\ref{fig:samples}), with little evidence of the bar, whereas the bar component shows the opposite pattern. The stellar halo component has a density distribution that decreases with distance from the centre, together with a central overdensity. We interpret this overdensity in the stellar halo component as a genuine feature rather than contamination from, or misclassification of, bar-associated stars, whose kinematics differ substatially (see Sect.~\ref{subsec:kin_maps}).

The bottom row shows the colour--magnitude diagrams (CMDs) of the three components. The polygons mark the regions associated with different evolutionary phases, following \citet{luri20}. The disc and bar samples have broadly similar CMD distributions, with most stars in the red giant branch (RGB) and asymptotic giant branch (AGB) regions; the bar sample contains a somewhat larger fraction of young stars. For the stellar halo, we show the bound (teal) and unbound (red) subsamples separately. Both show high density in the RGB and blue loop (BL) regions, while also containing some young stars.

\subsection{LMC in-plane kinematics 2D maps}
\label{subsec:kin_maps}

\begin{figure*}
    \centering
    \includegraphics[width=0.9\textwidth]{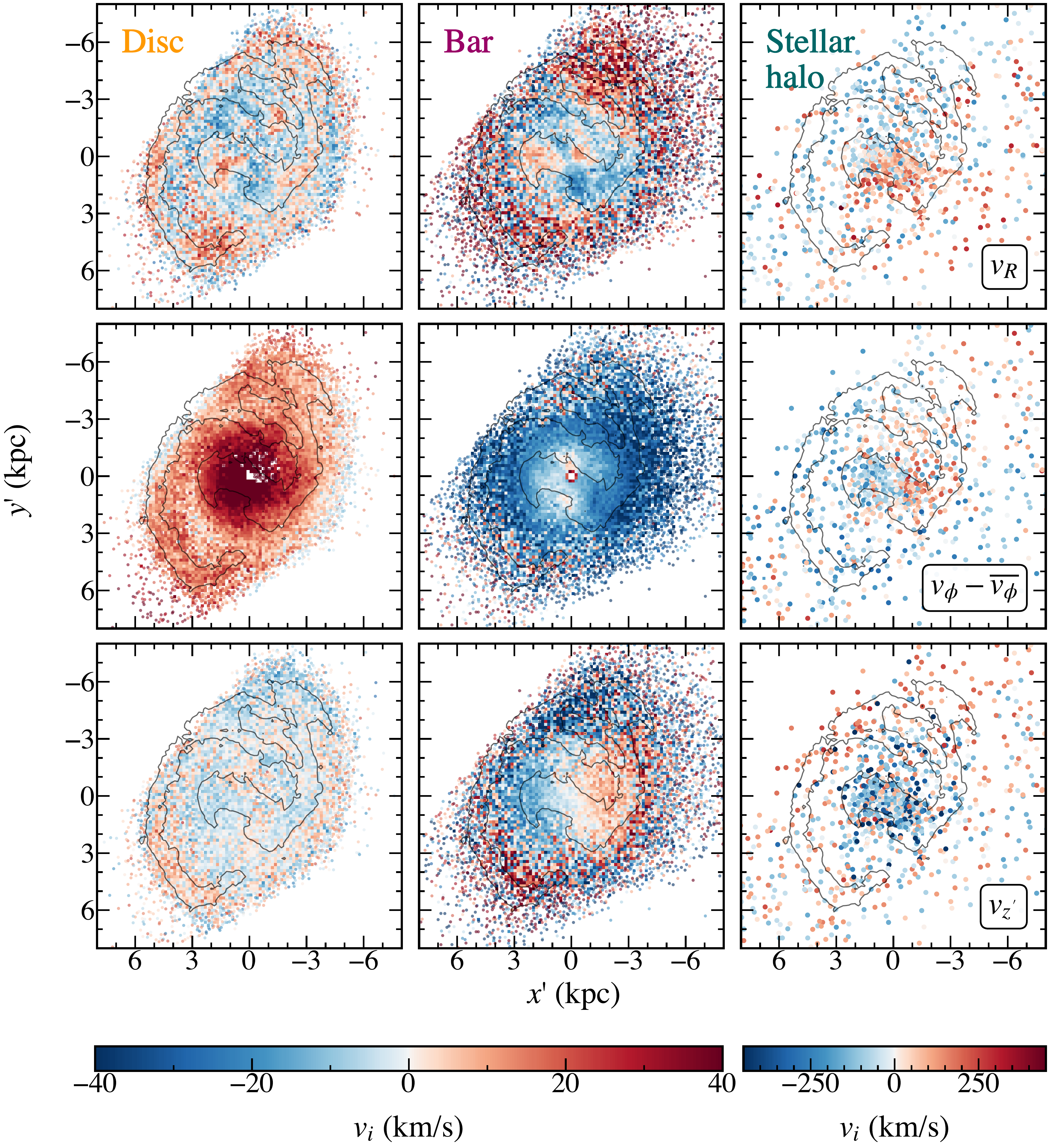}
    \caption{Comparison of the internal kinematics of the three LMC components. This plot shows the hard-assignment sample. From left to right: disc, bar, and stellar halo. From top to bottom, the rows display: the median radial velocity $v_R$ maps, the median residual tangential velocity $v_\phi-\overline{v_\phi}$ maps, and the vertical velocity $v_{z'}$ maps. Here, $\overline{v_\phi}$ is calculated for the full sample rather than separately for each component. We display bins containing three or more stars; otherwise, we show individual stars as a scatter plot. We note the different colorbar range for the disc and bar with respect to the stellar halo sample. The hole at $(x',y')=(0,0)$ in the middle panel arises because $\overline{v_\phi}$ is undefined at that location. For each colormap, we overplot a black contour separating overdense (LMC bar and spiral arm) and underdense regions, defined using a 0.4 kpc-bandwidth kernel density estimate \citep[see Sect.~4.2 of][]{jimenez-arranz23a}. All maps are shown in the LMC in-plane $(x', y')$ Cartesian coordinate system. To mimic how the LMC is seen in the sky, the plotted data has both axes inverted.}
    \label{fig:3d_velocities}
\end{figure*}

Figure~\ref{fig:3d_velocities} compares the internal kinematics of the three LMC components using the hard-assignment samples for clarity. From left to right, the columns show the disc, bar, and stellar halo. From top to bottom, the rows show maps of the median radial velocity $v_R$, the median residual tangential velocity $v_\phi-\overline{v_\phi}$, and the median vertical velocity $v_{z'}$. Here, $\overline{v_\phi}$ is calculated for the full sample rather than separately for each component.

The disc has lower radial velocities than the bar. The bar shows the quadrupolar pattern expected for a galactic bar, as previously reported by, for example, \citet{luri20,jimenez-arranz23a,jimenez-arranz24a}. This pattern is asymmetric, which may indicate that the bar is tilted relative to the rest of the disc \citep[see, e.g.,][]{Choi2018,jimenez-arranz25a,shuyu26,GCjimenez-arranz26c}. A similar kinematic pattern is also visible in the disc sample, possibly reflecting either contamination or the contribution of spiral-arm kinematics where the arms connect to the bar. The region of highest positive radial velocity is more pronounced (redder) in the disc sample than in the bar sample. Although the stellar halo resembles the bar near the galaxy centre (see the top panel of Fig.~\ref{fig:density_toomre_cmd}), their kinematics are clearly different. The stellar halo shows a bipolar pattern that is not aligned with the bar kinematics.

The median residual tangential velocity maps show distinct rotation patterns for the disc and bar, as expected from the Toomre diagram (see Fig.~\ref{fig:density_toomre_cmd}). The disc rotates faster than the full-sample average, whereas the bar rotates more slowly. In the disc sample, the point $(0,0)$ does not coincide with the centre of the distribution, which may reflect the presence of distinct LMC centres \citep[see, e.g., the visual example in Fig.~10 of][]{luri20}. The bar also shows some evidence of a quadrupolar pattern. In the stellar halo, the dipolar pattern in $v_\phi-\overline{v_\phi}$ is rotated by $90^\circ$ relative to the pattern in $v_R$.

In the vertical velocity maps, the disc has the smallest amplitudes. The bar shows a dipolar pattern, analysed by \citet{jimenez-arranz25a}, who suggested that it may be associated with a disc warp. Both the disc and bar samples show high positive vertical velocities at the end of the spiral arm. The stellar halo has negative vertical velocities near the galaxy centre, while its outer regions show a more mixed distribution.

\subsection{LMC in-plane kinematics profiles}
\label{subsec:kin_profil}

Using the two-dimensional kinematic maps presented in the previous section, we now examine how the kinematic quantities vary with LMC-centric radius, $R$. We collapse the data over azimuth, $\phi$, to obtain one-dimensional radial profiles. These profiles facilitate comparisons with external galaxies, where spatially resolved stellar kinematics are often summarised as radial profiles \citep[e.g.][]{falcon-barroso17,chemin18}, and with studies of the MW that examine the radial variation of stellar kinematics and velocity dispersions \citep[e.g.][]{GCkatz18,drimmel22}.

\begin{figure}
    \centering
    \includegraphics[width=\columnwidth]{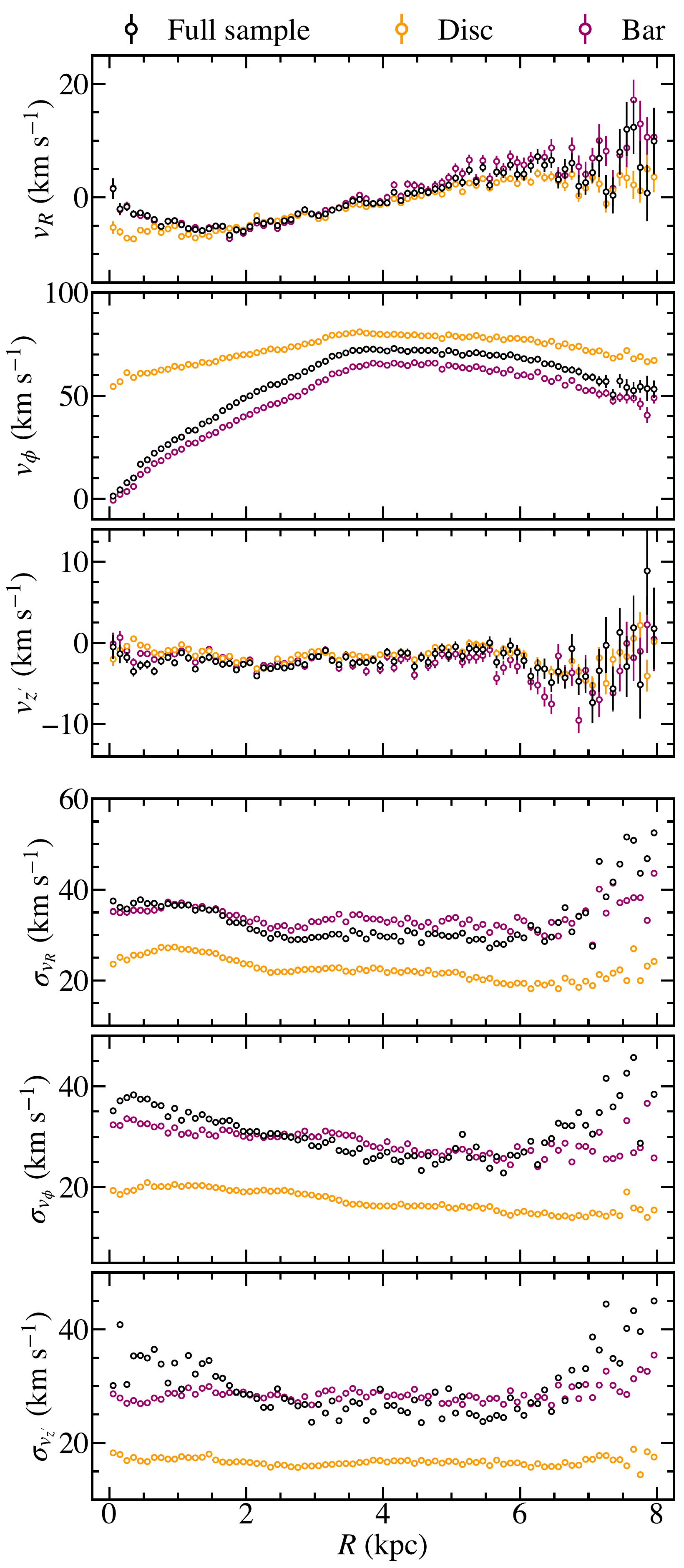}
    \caption{Radial profiles of the LMC kinematics. The upper three panels show the mean radial, tangential, and vertical velocities, $v_R$, $v_\phi$, and $v_{z'}$, respectively, as a function of galactocentric radius $R$. The lower three panels show the corresponding velocity dispersions. Results are shown for the full sample, disc, and bar; the disc and bar estimates are weighted by their respective membership probabilities. Error bars in the upper panels indicate the uncertainties on the mean velocities.}
    \label{fig:vel_profiles}
\end{figure}

Figure~\ref{fig:vel_profiles} shows the radial profiles of the mean velocity components and velocity dispersions for the full sample, disc, and bar. The disc and bar profiles are weighted by their respective membership probabilities. We do not show a separate profile for the stellar halo because here we focus on the planar structures. The azimuthal velocity of the disc is higher than that of the full sample and bar across most of the radial range: it rises from about $55\,\mathrm{km\,s^{-1}}$ in the inner regions to a broad maximum of around $80\,\mathrm{km\,s^{-1}}$, before declining slightly at larger radii. The full-sample and bar profiles rise from values near zero in the centre to roughly $70\,\mathrm{km\,s^{-1}}$ at intermediate radii, then gradually decline outwards. The mean radial velocities are mildly negative over much of the inner region and increase towards positive values at larger radii. The mean $v_{z'}$ remains predominantly negative, with larger deviations and uncertainties in the outer bins. The velocity dispersions generally decrease with radius over much of the sampled range, particularly for the disc, while the outermost bins show increased scatter.

\begin{figure}
    \centering
    \includegraphics[width=\columnwidth]{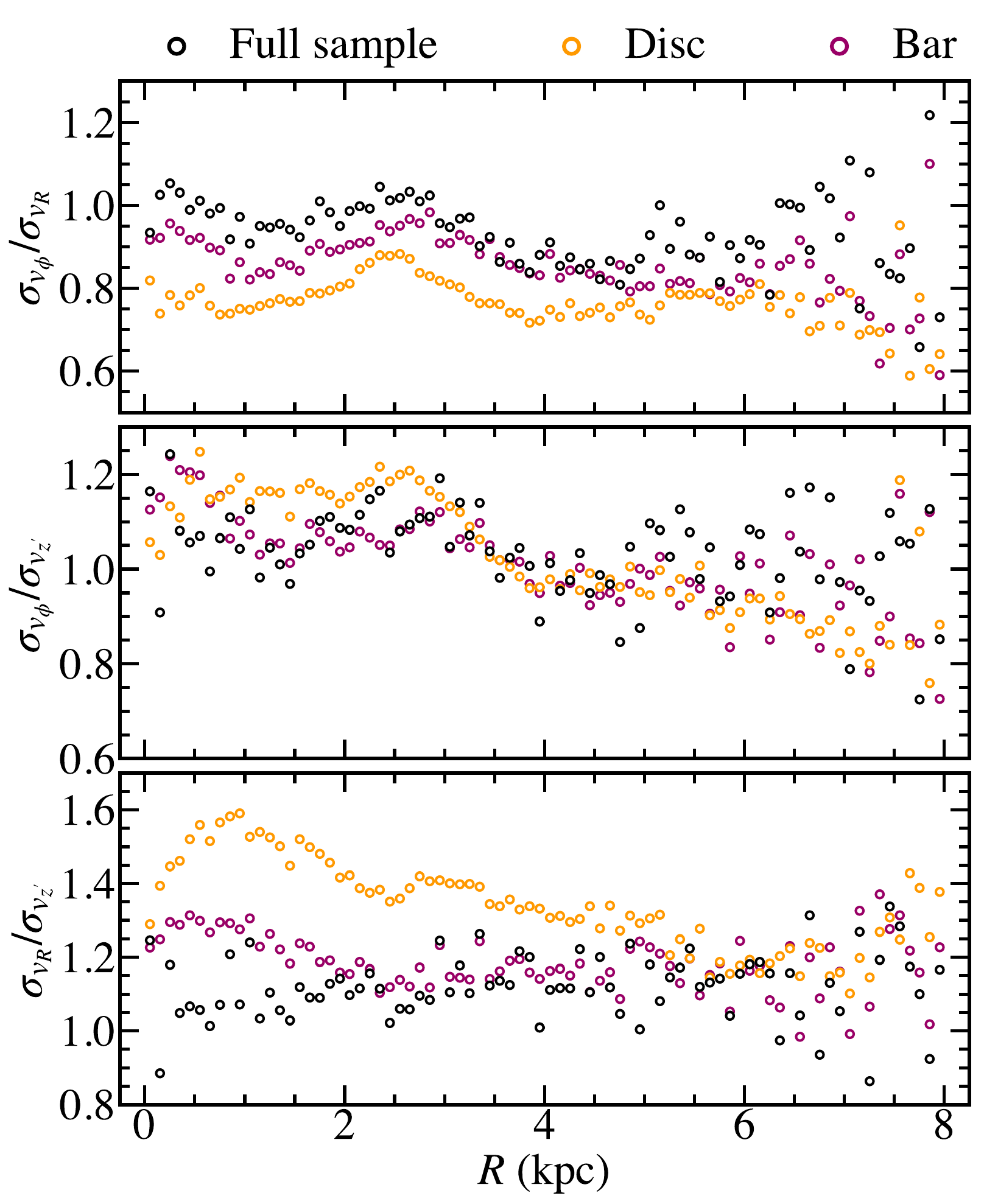}
    \caption{Radial profiles of the LMC velocity-dispersion ratios. From top to bottom, the panels show $\sigma_{v_\phi}/\sigma_{v_R}$, $\sigma_{v_\phi}/\sigma_{v_{z'}}$, and $\sigma_{v_R}/\sigma_{v_{z'}}$ as a function of galactocentric radius $R$. The full sample, disc, and bar are shown, with the disc and bar estimates weighted by their respective membership probabilities. The symbols and colours follow Fig.~\ref{fig:vel_profiles}.}
    \label{fig:disp_ratio}
\end{figure}

Figure~\ref{fig:disp_ratio} shows the corresponding velocity-dispersion ratios for the full sample, disc, and bar. As in Fig.~\ref{fig:vel_profiles}, we do not show a separate stellar-halo profile, since this comparison focuses on the planar structures. The disc has $\sigma_{v_\phi}/\sigma_{v_R}<1$ across most radii, indicating a larger radial than azimuthal dispersion; the full-sample and bar ratios are also generally below unity, though closer to it. All samples appear to have ``kinks'' in their profile, especially around $R'\approx2.5$ kpc, likely attributed to dynamical disequilibrium or the end of the LMC bar. The $\sigma_{v_\phi}/\sigma_{v_{z'}}$ ratio declines from values around or above unity in the inner regions to values typically below unity at larger radii. By contrast, $\sigma_{v_R}/\sigma_{v_{z'}}$ is generally above unity, especially for the disc, although the ratios vary with radius. The profiles become more scattered at large radii.

\subsection{Chemical characterisation of the LMC components}
\label{subsec:chem_composit}

We first examined the kinematic properties of the disc, bar, and stellar halo components. In this Section, we use the cross-matched \textsl{Gaia} DR4 and \textsl{APOGEE} DR17 data to study their metallicity distributions, [\(\alpha\)/Fe]–[Fe/H] abundance patterns.

\begin{figure}
    \centering
    \includegraphics[width=\columnwidth]{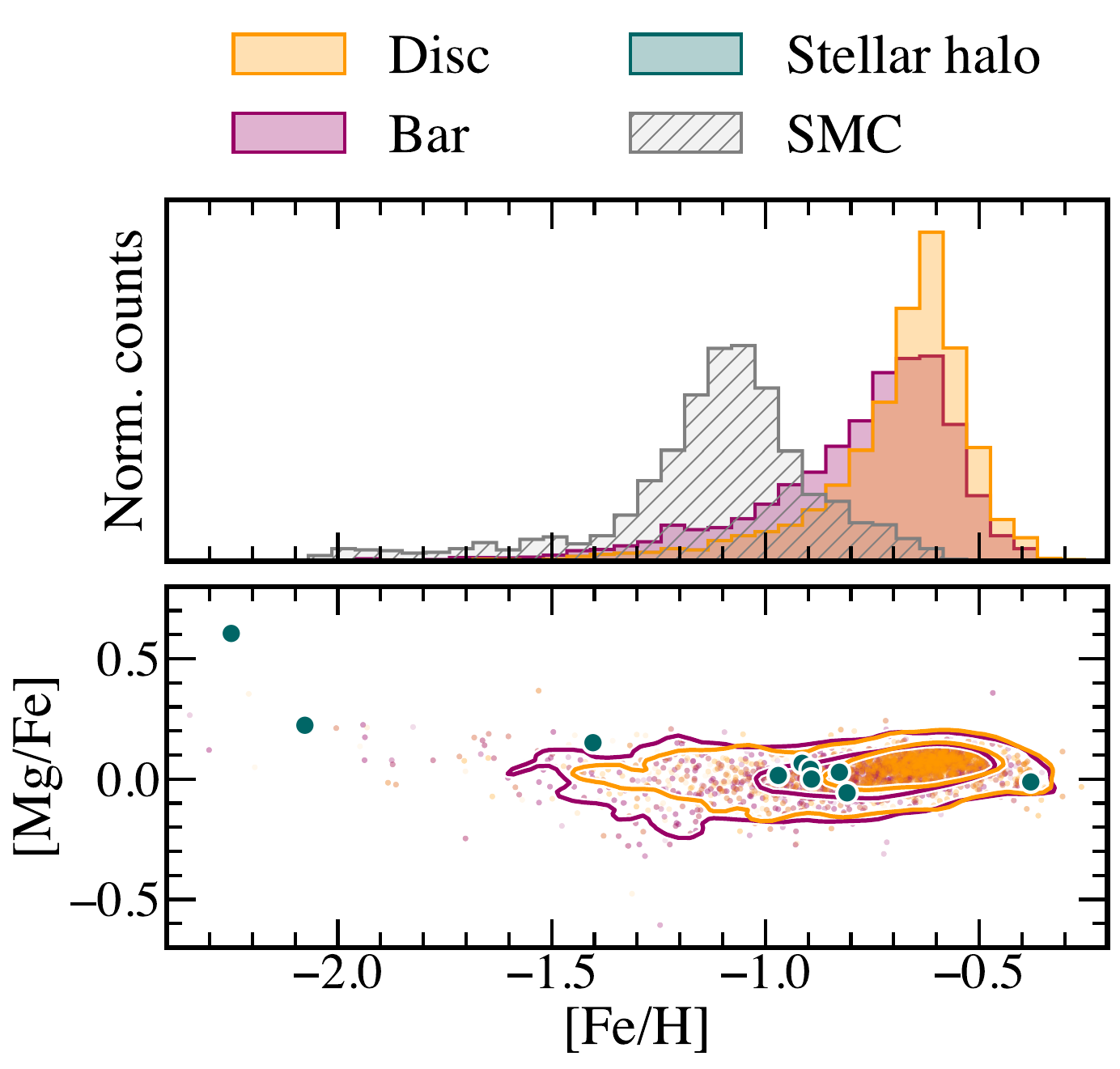}
    \caption{Chemical properties of the three LMC components based on APOGEE DR17 data. The top panel shows the metallicity distribution function (MDF), and the bottom panel shows the [Fe/H]–[Mg/Fe] plane. In both panels, the disc and bar are shown using the full LMC sample, with each star weighted by its membership probability; the stellar halo is omitted from the MDF because its sample contains only ten stars. In the bottom panel, halo stars are shown using the hard-assignment sample, while individual disc and bar stars are plotted with transparency scaled by their membership probabilities. The contours enclose approximately 68\% and 95\% of the binned, probability-weighted density for the disc and bar. The disc, bar, and halo are shown in golden orange, magenta, and teal, respectively, and the SMC comparison sample is shown in grey.}
    \label{fig:apogee}
\end{figure}

Figure~\ref{fig:apogee} shows the \textsl{APOGEE} DR17 metallicity and abundance distributions of the three LMC components. The hard-assigned cross-matched sample contains 1633 bar stars, 10 stellar halo stars, and 1108 disc stars. These counts describe the hard-assigned sample, while the distributions shown in the figure instead use the full cross-matched sample, with each star weighted by its membership probability. The top panel shows the metallicity distribution functions (MDFs) of the disc and bar. The halo is omitted because only ten stars are available in its hard-assigned sample. The disc and bar MDFs overlap substantially, although the disc distribution peaks at somewhat higher metallicity, while the bar extends to lower [Fe/H]. For comparison, the SMC sample has a more metal-poor MDF. 

The bottom panel shows the [$\mathrm{Mg}/\mathrm{Fe}$]--[Fe/H] plane. Disc and bar stars are plotted with transparency scaled by their respective membership probabilities, and the contours enclose approximately 68\% and 95\% of their binned, probability-weighted distributions. Both components occupy broadly similar abundance regimes, with the bar distribution extending further towards lower metallicities and lower [$\mathrm{Mg}/\mathrm{Fe}$]. The halo is shown using the hard-assigned sample; its ten stars span a broad range in both quantities, with an overdensity at [$\mathrm{Fe}/\mathrm{H}$] $\sim -0.8$ and [$\mathrm{Mg}/\mathrm{Fe}$] $\sim 0$.

\section{Structural and dynamical measurements of the LMC components}
\label{sec:measurements}

In this section, we measure the properties of the LMC bar and halo components. We first estimate the bar pattern speed in Sect.~\ref{subsec:bar_pattern}, then characterise the LMC halo by fitting a power-law model in Sect.~\ref{subsec:halo}.

\subsection{The LMC bar pattern speed}
\label{subsec:bar_pattern}

We estimate the LMC bar pattern speed using the DSS method \citep{dehnen23}. This method, implemented in the publicly available program \texttt{patternSpeed.py}\footnote{\url{https://github.com/WalterDehnen/patternSpeed}}, provides an unbiased, precise, and consistent means to simultaneously measure the bar pattern speed $\Omega_p$ and the bar orientation angle $\phi_b$ from individual snapshots of simulated barred galaxies. It measures the phase of the $m=2$ Fourier component of the stellar density distribution inside the bar region defined by $[R_{0},R_{1}]$, which gives the bar angle, and estimates its time derivative from the velocity field, yielding the pattern speed. This approach relies on the continuity equation, a known rotation centre, and the assumption that the density pattern is stationary in a frame rotating about the disc axis. The DSS method has been widely applied to both simulations \citep[e.g.][]{bland-hawthorn23,jimenez-arranz24a,jimenez-arranz24b,semczuk24,jimenez-arranz25b,jimenez-arranz26b} and 6D observational data of real galaxies \citep{jimenez-arranz24a,zhang24,araya25,jimenez-arranz26b} to estimate bar pattern speeds. We refer the reader to the main reference for the details on the method.

We apply the DSS method to the full and (hard-assigned) bar samples. We adopt the same initial radial limits as \citet{jimenez-arranz24a}, $R_{0}=0.75$~kpc and $R_{1}=2.3$~kpc. Given the smaller size of our \gaia line-of-sight velocity sample compared with the astrometric sample used by \citet{jimenez-arranz24a}, the radial bins are broader; the effective limits returned for both samples are $R_{0}=0.8$~kpc and $R_{1}=2.5$~kpc. Within this region, the full sample contains 88~617 stars, or 43\% of its 205~908 stars, while the bar sample contains 60~226 stars, or 54\% of its 110~789 stars. The full-sample measurement gives a bar angle of $149.9\pm0.6^\circ$ and a pattern speed of $\Omega_{\rm p}=1.1\pm1.0$~km\,s$^{-1}$\,kpc$^{-1}$. This is broadly compatible with the near-zero value of $-1.0\pm0.5$~km\,s$^{-1}$\,kpc$^{-1}$ reported by \citet{jimenez-arranz24a}. The bar sample gives a similar angle, $152.2\pm0.4^\circ$, but a higher pattern speed of $\Omega_{\rm p}=5.8\pm0.7$~km\,s$^{-1}$\,kpc$^{-1}$. The results are summarised in Table~\ref{tab:bar_pattern}. The implications of this finding are discussed in Sect.~\ref{discussion:bar}.

\begingroup
\setlength{\tabcolsep}{5pt}
\renewcommand{\arraystretch}{1.3}
\begin{table*}
\caption{Bar pattern speed and angle measured with the DSS method.}
\label{tab:bar_pattern}
\centering
\begin{tabular}{lccccccc}
\hline
\hline
Sample & $N$ & $N_{\rm bar}$ & \% & $R_{0}$ & $R_{1}$  & $\Omega_{\rm p}$ & $\phi_{\rm b}$ \\
\hline
Full sample & 205\,908 & 88\,617 & 43.0 & 0.8 & 2.5 & $1.1\pm1.0$ & $149.9\pm0.6$ \\
Bar         & 110\,789 & 60\,226 & 54.4 & 0.8 & 2.5 & $5.8\pm0.7$ & $152.2\pm0.4$ \\
\hline
\end{tabular}
\tablefoot{$N$ is the total number of stars in each sample, $N_{\rm bar}$ is the number of stars within the bar region used by the method, and \% is the fraction of the sample within that region. The initial radial limits are $R_{0}=0.75$~kpc and $R_{1}=2.3$~kpc; the effective limits returned by the method are listed for each sample. The inner and outer, $R_0$ and $R_1$, are in kpc. The bar pattern speed $\Omega_{\rm p}$ and phase angle $\phi_{\rm b}$ are in \kmskpc and degrees, respectively.}
\label{tab:bar_pattern}
\end{table*}
\endgroup

\subsection{The LMC stellar halo}
\label{subsec:halo}

We model the density profile of the stellar halo component using an elliptical power-law profile with a softened core,
\begin{equation}
    \label{eq:halo_dens}
    \Sigma(R) = \left(1+\frac{R}{R_0}\right)^{-\alpha},
\end{equation}
where $R=\sqrt{x_c'^2 + (y_c'/q_h)^2}$ is the elliptical radius, $\alpha$ is the power-law exponent, $R_0$ is the scale (core) radius, and $q_h$ is the projected axis ratio. Here, $x_{c}'$ and $y_{c}'$ are the shifted and rotated LMC-centred Cartesian coordinates,
\begin{equation}
\begin{aligned}
    x_{c}' = (x'-x'_0)\cos\phi + (y'-y'_0)\sin\phi, \\
    y_{c}' = -(x'-x'_0)\sin\phi + (y'-y'_0)\cos\phi, 
\end{aligned}
\end{equation}
where $(x'_0,y'_0)$ is the centroid for the de-projected $(x',y')$ coordinates, and $\phi$ is the position angle of the major axis, measured counter-clockwise from the $x'$ axis (i.e., specifically, from $-\pi/2$ to $\pi/2$).

We then follow the same formalism as in Horta \& Jiménez-Arranz 2026: the probability density of a star at $(x_c',y_c')$ is a mixture of the halo profile and a uniform background, each normalised separately over the survey footprint using the \textsl{Gaia} effective selection function of the $v_\mathrm{LOS}$ subsample, $S_{\text{eff}}(x',y',G,G_\textrm{BP}\!-\!G_\textrm{RP})$, that depends on position, magnitude and colour (see the main reference for all the details). Each star is weighted by its XDGMM stellar-halo membership probability, $p_{h,i}$, so that the weighted log-likelihood is
\begin{equation}
    \ln\mathcal{L} = \sum_i p_{h,i}\,\ln\left[p(x'_i,y'_i\mid\boldsymbol{\vartheta}) + \epsilon\right],
    \label{eq:log_likelihood_halo}
\end{equation}
where $\boldsymbol{\vartheta}=\{x'_0, y'_0,R_0,\alpha,q_h,\phi_h\}$ and $\epsilon=10^{-12}$ is a small numerical floor that stabilises the logarithm and the normalisation. We optimise this model and infer the posterior distribution of $\boldsymbol{\vartheta}$ using \texttt{JAX} \citep{jax2018github}, \texttt{NumPyro} \citep{numpyro} and the gradient-based No-U-Turn Sampler (NUTS; \citealp{NUTS}). We run two chains, each with \texttt{num\_warmup}$=500$ warm-up steps and \texttt{num\_samples}$=1000$ post-warm-up samples.

We adopt uniform priors on all parameters: $x'_0,y'_0\sim\mathcal{U}(-1,1)$ kpc; $R_0\sim\mathcal{U}(0.1,20)$ kpc; $\alpha\sim\mathcal{U}(0.1,20)$; $q_h\sim\mathcal{U}(0.05,1)$; and $\phi_h\sim\mathcal{U}(-\pi/2,\pi/2)$. We find $\hat{R}\simeq1$ for all parameters, confirming that the chains have converged; the posteriors of our model parameters are well-behaved and do not pile up against their prior bounds.

\begin{figure*}
    \centering
    \includegraphics[width=0.9\textwidth]{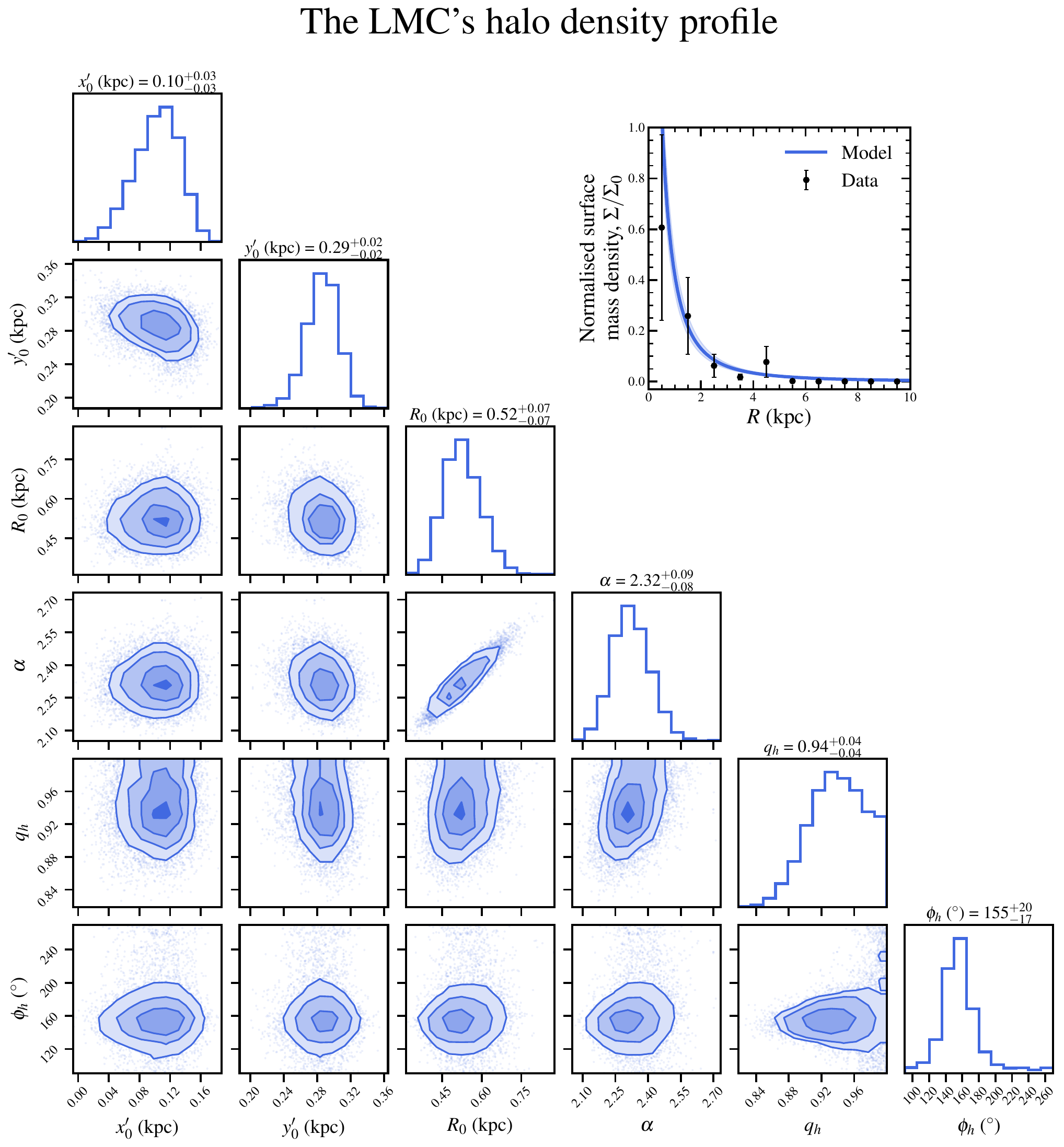}
    \caption{Best-fitting power-law model for the LMC stellar-halo density profile. The right-hand panel compares the observed, normalised surface-mass-density profile (black points) with the best-fitting model (blue curve); the shaded region shows the model uncertainty. The lower-triangle corner plot shows the posterior distributions and covariances of the model parameters: the centre coordinates $(x'_0,y'_0)$, scale radius $R_0$, power-law slope $\alpha$, flattening $q_h$, and major-axis position angle $\phi_h$. The one-dimensional histograms show the marginal posteriors, and the values above them give the inferred parameters and uncertainties.}
    \label{fig:halo_corner}
\end{figure*}

Figure~\ref{fig:halo_corner} shows the posterior distributions of the fitted parameters, and Table~\ref{tab:halo_fit} summarises the results. We find that an elliptical power-law profile with a slope of $\alpha=2.32_{-0.08}^{+0.09}$, an axis ratio of $q_{h}=0.94_{-0.04}^{+0.04}$, and a scale radius of $R_0=0.52_{-0.07}^{+0.07}\,\mathrm{kpc}$ provides a good fit to the halo's normalised surface-mass-density profile. The inferred profile is close to spherical, with only mild flattening. The best-fitting halo centre is offset from the adopted origin, at $(x'_0,y'_0)=(0.10_{-0.03}^{+0.03},\,0.29_{-0.02}^{+0.02})\,\mathrm{kpc}$, and its major axis has a position angle of $\phi_{h}=155_{-17}^{+20}$\degrnospace.

\begingroup
\setlength{\tabcolsep}{6pt}
\renewcommand{\arraystretch}{1.5}
\begin{table}
\caption{Best-fitting parameters of the power-law halo model.}
\centering
\small
\begin{tabular}{llc}
\hline
\hline
 & Parameter & Value \\
\hline
Power-law halo model  & $x'_0$ & $0.10_{-0.03}^{+0.03}$ \\
($P_{\rm halo}$ weighted) & $y'_0$ & $0.29_{-0.02}^{+0.02}$ \\
 & $R_0$ & $0.52_{-0.07}^{+0.07}$ \\
 & $\alpha$ & $2.32_{-0.08}^{+0.09}$ \\
 & $q_h$ & $0.94_{-0.04}^{+0.04}$ \\
 & $\phi_h$ & $155_{-17}^{+20}$ \\
\hline
\end{tabular}
\tablefoot{The centre coordinates ($x'_0$, $y'_0$) and scale radius $R_0$ are given in kpc, and the position angle $\phi_h$ in degrees; $\alpha$ and $q_h$ are dimensionless. Values are the posterior medians, with lower and upper uncertainties as 14th at 86th percentiles.}
\label{tab:halo_fit}
\end{table}
\endgroup

\section{Discussion}
\label{sec:discussion}

In this work, we use the stellar in-plane kinematics to separate a large LMC sample into three components (the disc, bar, and candidate stellar halo) and to examine their properties individually. To our knowledge, this is the first kinematic decomposition of the LMC to identify all three components within a single framework. It builds on the established picture of the LMC as a structured, interacting galaxy, while providing a way to distinguish the kinematics of its overlapping components; it also extends component-by-component studies of resolved stellar populations, long pursued in the MW, to a lower-mass galaxy beyond our own. 

In this section, we discuss the decomposition and the evidence for distinct components. More specifically, Sect.~\ref{discussion:disc} examines the disc’s structure and kinematics; Sect.~\ref{discussion:bar} considers the bar pattern speed; and Sect.~\ref{discussion:halo} discusses the detection and characterisation of the candidate stellar halo in the context of previous LMC and MW studies.

\subsection{Structure of the LMC's disc}
\label{discussion:disc}

The radial profiles in Fig.~\ref{fig:vel_profiles} show that the disc rotates faster than the bar and the full sample over most of the sampled radial range, reaching a broad maximum of approximately $80\,\mathrm{km\,s^{-1}}$. The mean radial velocity is mildly negative in the inner regions and increases towards positive values at larger radii, while the mean vertical velocity remains predominantly negative. The velocity dispersions generally decrease with radius, particularly for the disc. The ratios in Fig.~\ref{fig:disp_ratio} show that $\sigma_{v_\phi}/\sigma_{v_R}<1$ across most radii for the disc, with the full-sample and bar ratios also generally below unity but closer to one. The ratio $\sigma_{v_\phi}/\sigma_{v_{z'}}$ tends to decrease outwards, whereas $\sigma_{v_R}/\sigma_{v_{z'}}$ is generally above unity, especially for the disc. Thus, the disc's random motions are typically more radially than azimuthally or vertically extended, although the ratios vary with radius and become more scattered in the outer bins.

A useful comparison with other galaxies, like the MW, is provided by Fig.~3 of \citet{khanna26}, which maps $\sigma_Z/\sigma_R$ and $\sigma_\phi/\sigma_R$ for young giants and older RGB stars. Both analyses find that the radial dispersion is generally larger than the azimuthal dispersion over substantial parts of the disc. The authors also show that the ratios vary spatially and between stellar populations, with the bar leaving a clear imprint on the dispersion field. This cautions against interpreting a radially averaged ratio as a single, global property of a disc. A further comparison of these dispersion profiles across stellar populations, as carried out for the vertical kinematics of the LMC by \citet{jimenez-arranz25a}, will be presented in future work.

The profiles reveal organized rotation and radial variation in the velocity dispersions, but they do not by themselves establish whether the LMC disc is in dynamical equilibrium. Azimuthal averaging can smooth over spatially coherent streaming and asymmetries, while the mildly negative inner radial velocities and predominantly negative vertical velocities indicate that not all of the observed motion is random support about a stationary configuration. Conversely, the smooth profiles do not, on their own, demonstrate strong disequilibrium. We therefore interpret them as showing coherent mean disc structure alongside kinematic features that may be associated with the bar, spiral structure, and tidal perturbations. 

The kinematic structure discussed above may also be relevant to radial migration in the LMC disc. Using KRATOS simulations \citep{jimenez-arranz23a} of LMC-like systems, \citet{hebrail25} found that satellite pericentre passages can trigger wave-like radial migration, linking tidal forcing and non-axisymmetric structures to the redistribution of stars and changes in the radial metallicity distribution. Independently, \citet{lu26} inferred stellar birth radii in the LMC and found that radial migration was enhanced at several epochs, particularly for stars younger than $5\,\mathrm{Gyr}$ and during periods of enhanced star formation. The velocity profiles and dispersion ratios measured here do not, on their own, demonstrate that radial migration has occurred or allow us to quantify its strength. They nevertheless provide a present-day kinematic context for this process. A direct assessment will require following stellar guiding radii or combining population-resolved kinematics with chemical abundances, and is left for future work.

The Jeans equations can provide useful dynamical constraints for the LMC, provided their assumptions and limitations are considered. Horta \& Jiménez-Arranz (2026) tested a Jeans-based method on KRATOS simulations of LMC-like systems and found that it could recover the circular-velocity curve with an average bias of approximately $5$--$10\%$, including in systems with moderate departures from equilibrium and axisymmetry. They also applied the method to the LMC data to infer its circular-velocity and enclosed-mass profiles. However, that analysis used the full kinematic sample and was not a Jeans analysis of the disc component isolated by our decomposition. Applying the method to our component-resolved samples would therefore require a separate treatment of their density profiles, velocity moments, and departures from equilibrium; this is beyond the scope of the present work.

The epicyclic approximation provides a related, but limited, reference point. For near-circular orbits in a nearly axisymmetric disc, it predicts a relation between the radial and azimuthal dispersions \citep[$\sigma_{v_{\phi}}/\sigma_{v_{R}}\sim1/\sqrt{2}$;][]{binney08}. The observed tendency for $\sigma_{v_\phi}/\sigma_{v_R}<1$ is qualitatively consistent with radially biased motions, but testing the epicyclic prediction quantitatively would require a reliable circular-speed curve and a region where non-circular motions are subdominant. The bar and spatially varying velocity field make those assumptions uncertain, particularly in the inner disc. Future analyses that retain the two-dimensional structure of the velocity moments and model the bar and tidal response will be needed to establish how well equilibrium and epicyclic descriptions apply to the LMC in these more structurally stable inner regions.

\subsection{The LMC's bar pattern speed}
\label{discussion:bar}

The pattern speed measured for the hard-assigned bar sample, $\Omega_{\rm p}=5.8\pm0.7\,\mathrm{km\,s^{-1}\,kpc^{-1}}$, is low compared with values typical of rapidly rotating bars. It is also consistent, within the differences in sample selection and methodology, with the very slow pattern speeds reported by \citet{araya25}. Using the DSS method on \gaia DR3 astrometry, they found values ranging from $-0.9$ to $6.6\,\mathrm{km\,s^{-1}\,kpc^{-1}}$ across stellar evolutionary phases. They further showed that the inferred speed varies with population: less evolved stars tend to yield lower values, while more evolved populations tend to yield higher ones. Our measurement therefore falls within the range they report and supports the picture that the LMC bar is rotating unusually slowly. A single pattern speed may not fully describe the bar if its different stellar populations trace kinematic patterns with different speeds.

This result can be compared with \citet{jimenez-arranz24a}, who measured $\Omega_{\rm p}=-1.0\pm0.5\,\mathrm{km\,s^{-1}\,kpc^{-1}}$ using the DSS method, and $\Omega_{\rm p}=18.5^{+1.2}_{-1.1}\,\mathrm{km\,s^{-1}\,kpc^{-1}}$ using a bisymmetric velocity model. The latter corresponds to a corotation radius of $R_{\rm c}=4.20\pm0.25\,\mathrm{kpc}$ and a corotation-to-bar-length ratio of $1.8\pm0.1$, consistent with a slow bar. The difference between our estimate and their DSS measurement is modest in absolute terms, given that both indicate a bar rotating very slowly. The higher value from the bisymmetric velocity model is not a direct measurement using the same method, and the two estimates rely on different assumptions about how the bar's kinematic signature is identified. The range of values obtained from the Tremaine--Weinberg method in \citet{jimenez-arranz24a} also highlights the sensitivity of that method to the orientation of the reference frame and the viewing angle of the bar.

The difference between our full sample and bar sample estimates is also informative. The full sample gives $\Omega_{\rm p}=1.1\pm1.0\,\mathrm{km\,s^{-1}\,kpc^{-1}}$, whereas the hard-assigned bar sample yields $5.8\pm0.7\,\mathrm{km\,s^{-1}\,kpc^{-1}}$. This suggests that stars assigned specifically to the bar carry a stronger or more coherent rotating bisymmetric signal than the full sample, which also includes stars belonging to the disc and other components. The two measurements are not independent determinations of a rigid bar's speed: they use different mixtures of stars, and the full sample result can be diluted by the kinematics of the surrounding disc. The agreement in bar angle between the samples, alongside their different pattern speeds, is consistent with this interpretation.

A plausible physical explanation for the LMC's very low inferred pattern speed is its recent interaction with the SMC. Simulations of LMC--SMC encounters have shown that tidal forcing can strongly perturb the LMC's inner disc and may temporarily slow, or even halt, the bar's rotation. In particular, \citet{jimenez-arranz25b} found in KRATOS simulations \citep{jimenez-arranz24b} that a close second pericentric passage can weaken the bar until it nearly disappears, after which it reforms with a much lower pattern speed. In one model, $\Omega_{\rm p}$ falls from approximately $20\,\mathrm{km\,s^{-1}\,kpc^{-1}}$ to nearly zero in less than $75\,\mathrm{Myr}$. The regenerated bar then remains at $\Omega_{\rm p}\lesssim3$--$5\,\mathrm{km\,s^{-1}\,kpc^{-1}}$ for about $100\,\mathrm{Myr}$ before recovering. Our measured value is slightly above, but close to, this temporarily slow phase. This agreement makes a recent tidal interaction with the SMC a physically plausible explanation for the LMC's unusually slow bar, although it does not establish that the present measurement captures the same transient stage as the simulations.

The population dependence reported by \citet{araya25} also suggests that the response to the interaction may differ between stellar populations: younger and older stars have different kinematics in the bar region, so they need not yield identical estimates of its pattern speed. These interpretations remain tentative, since the measurement can also be affected by non-equilibrium motions, spiral structure, sample selection, and observational systematics. In particular, the interaction scenario is a plausible physical interpretation of the low value, rather than a unique explanation established by the present measurement.

\subsection{Detection and characterisation of the LMC's stellar halo}
\label{discussion:halo}

While only amounting to a small fraction of their total stellar mass budget (in the LMC estimated to be $\approx2.2\times10^8\,M_{\odot}$, see Table~\ref{tab:gaussian_fits}), the stellar haloes of galaxies retain the pivotal clues to discerning their mass assembly history and the formation of their first stars. This is because in addition to the oldest stars formed \textit{in situ}, the stellar haloes of galaxies retain the fossilised debris of different building blocks accreted under the hierarchical mass assembly framework; a pivotal prediction from $\Lambda$-CDM cosmology. 

Due to the scarcity of data, examining the resolved properties of stellar halo populations has been limited to the MW; this has yield many fruitful findings, including when major accretion events happened \citep[e.g.][]{Belokurov2018, Helmi2018, Helmi2020,Horta2021, Massari2026}, how much mass comprises this Galactic component \citep[e.g.][and references therein]{Deason2024}, when the Galaxy transformed from a radially supported system into a rotationally supported one \citep[e.g.][Horta et al., submitted]{Belokurov2022, Chandra2024, Viswanathan2025, Feltzing2026}, or how star formation and chemical enrichment occured in the early Universe \citep[e.g.][]{Vincenzo2019,Monty2020,Hasselquist2021, Fernandes2023, Horta2023, Johnson2023}. However, the MW is just one galaxy. To understand the formation of stellar haloes and place crucial constraints on low-mass galaxy formation in the early Universe, it is pivotal to examine the properties of stellar haloes in galaxies varying in mass and formed over different cosmic epochs.

The LMC/SMC provide the ideal extra-Galactic test bed to study the properties of stellar haloes. Their proximity has enabled detailed studies and follow-up surveys of their resolved stellar populations; this has afforded a detailed look at galaxy formation, and the formation of their stellar haloes, in the lower-mass regime. Using a sample of $\sim40$ RR\,Lyrae stars in the inner regions of the LMC, \citet{Minniti_2003} identified a population with higher velocity dispersion ($\sigma=53\pm10$ km s$^{-1}$) than its disc component, claiming the first discovery of the LMC stellar halo; this was subsequently modelled using King profiles by \citet{Alves_2004} to show that its core radius extended $\approx1.42$ kpc. Follow-up studies using larger samples of RR\,Lyrae support this initial finding \citep{Borissova2004,Borissova2006, Pejcha2009}, suggesting that this population is also rather [Fe/H]-poor ($\approx-1.5$). However, other works claim that the distribution of this RR\,Lyrae sample appears to follow the LMC disc/bar \citep{Subramaniam2006,Subramaniam_2009}, questioning the reality of this identified stellar halo component. Using a larger sample of distant giants part of a survey focusing on the peripheries of the LMC, \citet{Majewski2009} showed that extended populations make up a diffuse structure enveloping the LMC, that shows a broad [Fe/H] distribution averaging at [Fe/H]$\sim-1$, and appears to fit a shallow Vaucouleurs profile; the authors argue that this sample provides chemical-kinematic evidence for a stellar halo encompasing the LMC.

In this work, we have presented substantial evidence for the detection of a stellar halo in the LMC (Fig.~\ref{fig:density_toomre_cmd}), characterised its properties (Fig.~\ref{fig:halo_corner}), and identified more than $1000$ highly-likely candidate halo members (Table~\ref{tab:gaussian_fits}) through an in-plane kinematic decomposition (Fig.~\ref{fig:GMM}). Figure~\ref{fig:density_toomre_cmd} shows that most of the halo candidate sample consists of RGB and BL stars, while approximately 19\% of the stars are unbound, most of them RGB stars. These unbound stars may have been stripped during the most recent interaction with the SMC, which is expected to have crossed the LMC disc approximately $200$ Myr ago \citep[e.g.][]{olsen11,Choi2022,Cullinane2022a,Cullinane2022b,wang26}. This interpretation is consistent with the SMC’s orbit and with the asymmetric distribution of $v_{z'}$ in Fig.~\ref{fig:GMM}, where most stars have negative velocities, corresponding to motion away from the MW. However, a more detailed kinematic characterisation of the halo, including a search for substructures such as the chevrons found in the MW \citep[e.g.][]{belokurov23,dillamore23,zhu26} and a more in-depth chemical analysis when suitable data become available, is left for future work.

\section{Conclusions}
\label{sec:conclusions}

\gaia DR4 provides a large sample of LMC stars with astrometric and line-of-sight velocity measurements, enabling us to separate its main stellar components using their kinematics. In this work, we apply XDGMM to the in-plane velocity space and identify the disc, bar, and a candidate stellar halo. We use the resulting membership probabilities to examine the spatial, kinematic, and chemical properties of these components. Our main findings are:

\begin{itemize}
    \item The membership-weighted density maps show how the disc, bar, and stellar halo are distributed across the LMC. Applying the XDGMM to the in-plane velocity space separates these three components (Fig.~\ref{fig:GMM} and Table~\ref{tab:gaussian_fits}). Hard-assigned samples contain 42\,430 disc stars, 110\,789 bar stars, and 1487 halo stars; 51\,202 stars remain unclassified.

    \item Taking the estimate of the total stellar mass in the LMC ($\approx2.2\times10^9\,M_{\odot}$) from \citet{vdm02}\footnote{This number is determined by subtracting $\approx0.5\times10^9\,M_{\odot}$ from \citet{Kim1998} to the total visible LMC mass from \citet{vdm02}.} and the weights from our XDGMM method, we estimate a stellar mass of the LMC disc, bar, and stellar halo components of: $M_{\star,\rm disc}\approx0.74\times10^9\,M_{\odot}$, $M_{\star,\rm bar}\approx1.47\times10^9\,M_{\odot}$, and $M_{\star,\rm halo}\approx0.22\times10^8\,M_{\odot}$; this result indicates that the majority of the stellar mass in the LMC is in its bar component.

    \item The component samples have distinct spatial, kinematic, and colour--magnitude distributions (Fig.~\ref{fig:density_toomre_cmd}). The halo has a broad velocity distribution and a central overdensity, and 19\% of its stars lie above the adopted escape-speed threshold.

    \item The two-dimensional velocity maps reveal distinct kinematic patterns (Fig.~\ref{fig:3d_velocities}): the disc rotates faster than the full sample, the bar shows a quadrupolar radial-velocity pattern, and the halo has a misaligned bipolar structure.

    \item The radial profiles show that the disc rotates faster than the bar and full sample, reaching about $80~\mathrm{km\,s^{-1}}$ (Fig.~\ref{fig:vel_profiles}). Velocity dispersions generally decrease with radius, while their ratios further distinguish the components (Fig.~\ref{fig:disp_ratio}).

    \item The disc and bar have overlapping metallicity and [Mg/Fe] distributions, although the bar extends to lower [Fe/H] and [Mg/Fe] (Fig.~\ref{fig:apogee}). The \textsl{APOGEE} sample is too small to characterise the halo chemistry.

    \item The DSS method gives similar bar angles for the full and bar samples but different pattern speeds,  $\Omega_p = 1.1 \pm 1.0$ and $5.8 \pm 0.7~\mathrm{km\,s^{-1}\,kpc^{-1}}$, respectively (Table~\ref{tab:bar_pattern}), highlighting the sensitivity of the measurement to sample selection.

    \item The kinematic decomposition provides substantial evidence for a stellar halo in the LMC. Its spatial distribution is well described by an elliptical power-law profile (Fig.~\ref{fig:halo_corner} and Table~\ref{tab:halo_fit}), with a slope of $\alpha=2.32_{-0.08}^{+0.09}$, an axis ratio of $q_{h}=0.94_{-0.04}^{+0.04}$, and a scale radius of $R_0=0.52_{-0.07}^{+0.07}\,\mathrm{kpc}$. The fitted halo centre is located at $(x'_0,y'_0)=(0.10_{-0.03}^{+0.03},\,0.29_{-0.02}^{+0.02})\,\mathrm{kpc}$ relative to the adopted origin, and its major axis has a position angle of $\phi_{h}=149_{-31}^{+16}$\degr. We also find that $\sim19\%$ of the stars assigned to the halo are unbound (Fig.~\ref{fig:density_toomre_cmd}).
    
\end{itemize}

This kinematic decomposition provides a new way to study the LMC’s disc, bar, and stellar halo using a large sample with five-dimensional phase space information. The component membership probabilities offer a flexible resource for future work on the structure and evolution of the LMC. In particular, expanding the chemical sample of halo stars and establishing its spatial extent and dynamical status will be important steps towards understanding its origin.

\section*{Data availability}

The table of XDGMM decomposition probabilities is only available in electronic form at the CDS via anonymous ftp to cdsarc.u-strasbg.fr (130.79.128.5) or via \url{http://cdsweb.u-strasbg.fr/cgi-bin/qcat?J/A+A/}. The LMC membership probabilities and in-plane coordinates are provided in the \texttt{lmc\_smc\_members} table in the \gaia Archive\footnote{We warn the reader that the columns \texttt{vx\_prime\_vlos} and \texttt{vz\_prime\_vlos} are affected by a known issue; see \url{https://www.cosmos.esa.int/web/gaia/dr4-known-issues\#PVPlmc_smc_incorrect_missing_values}.}.

\begin{acknowledgements}

We thank the organisers and participants of the XMC III: Clouds over the Pyrenees workshop, held on 6–19 September 2026, for the fruitful discussions that contributed to this project.

OJA acknowledges funding from ``Swedish National Space Agency 2023-00154 David Hobbs The GaiaNIR Mission'' and ``Swedish National Space Agency 2023-00137 David Hobbs The Extended Gaia Mission''. 

DH aknowledges support from the UKRI Science and Technology Facilities Council under project 101148371 as a Marie Skłodowska-Curie Research Fellowship.

This work has made use of data from the European Space Agency (ESA) mission {\it Gaia} (\url{https://www.cosmos.esa.int/gaia}), processed by the {\it Gaia} Data Processing and Analysis Consortium (DPAC, \url{https://www.cosmos.esa.int/web/gaia/dpac/consortium}). Funding for the DPAC has been provided by national institutions, in particular the institutions participating in the {\it Gaia} Multilateral Agreement.

\\
\textit{Software:}
\textsc{astroML} \citep{Holoien2017},
\textsc{cmasher} \citep{cmasher},
\textsc{corner} \citep{corner},
\textsc{ipython} \citep{ipython},
\textsc{jax} \citep{jax},
\textsc{jupyter} \citep{jupyter},
\textsc{matplotlib} \citep{matplotlib},
\textsc{numpy} \citep{numpy},
\textsc{numpyro} \citep{numpyro},
\textsc{nuts} \citep{NUTS},
\textsc{pandas} \citep{pandas...paper, pandas...software},
\textsc{scikit-learn} \citep{sklearn}
\end{acknowledgements}

\bibliographystyle{aa}
\bibliography{refs} 
\label{lastpage}

\end{document}